\documentclass[namedreferences
    ,hyperref
    ,optionalrh
    ]{spr-sola}
\usepackage{graphicx}        
\usepackage{color}           
\usepackage{amsmath}

\chardef\us=`\_

\definecolor{blue}{RGB}{40,5,195}
\hypersetup{
    colorlinks=true,
    linkcolor=blue,
    citecolor=blue,
    urlcolor=blue,
} 

\begin{document}

\begin{frontmatter}

\title{Analysis of windowing functions for the High Altitude THz Solar photometer (HATS) signal acquisition system}

\author[addressref={aff1,aff5},email={gedeane.kenshima@mackenzista.com.br}]{\inits{G.}\fnm{Gedeane Gomes da Silva}~\snm{Kenshima}\orcid{0000-0002-0095-7529}}

\author[addressref={aff1,aff6}]{\inits{D.}\fnm{Daniel}~\snm{Rodrigues de Sousa}}\orcid{0000-0001-6572-6513}

\author[addressref=aff2]{\inits{T.}\fnm{Tiago}~\snm{Giorgetti}\orcid{0000-0001-5057-9485}}

\author[addressref=aff1]{\inits{L.A.}\fnm{Lúcia Akemi Miyazato}~\snm{Saito}\orcid{0000-0001-7157-1191}}

\author[addressref={aff1,aff3},corref,email={paulo@craam.mackenzie.br}]{\inits{P.J.A.}\fnm{Paulo J. A.}~\snm{Simões}\orcid{0000-0002-4819-1884}}

\author[addressref={aff1,aff4}]{\inits{C.G.}\fnm{Carlos Guillermo}~\snm{Giménez de Castro}\orcid{0000-0002-8979-3582}}
\address[id=aff1]{Center for Radio Astronomy and Astrophysics Mackenzie, Engineering School, Mackenzie Presbyterian University, SP, 01301-000, Brazil}

\address[id=aff5]{Faculdade de Tecnologia Santo André, Centro Estadual de Educação Tecnológica Paula Souza, Santo André, SP, Brazil}

\address[id=aff6]{Faculdade de Tecnologia Itaquera Prof. Miguel Reale, Centro Estadual de Educaç\~ao Tecnol\'ogica Paula Souza, São Paulo, SP, Brazil}

\address[id=aff2]{Giorgetti Engenharia, São Paulo, SP, Brazil}

\address[id=aff3]{School of Physics and Astronomy - University of Glasgow, Glasgow, G12 8QQ, Scotland, United Kingdom}

\address[id=aff4]{Instituto de Astronomía y Física del Espacio, Ciudad Autónoma de Buenos Aires, C1428EGA, BA, Argentina}

\runningauthor{Kenshima et al.}
\runningtitle{Analysis of the HATS telescope acquisition system}

\begin{abstract}
This work presents computational and experimental methods for restoring solar infrared signals (terahertz range) obtained by the ground-based High Altitude Terahertz Solar (HATS) photometer, developed at the Center for Radio Astronomy and Astrophysics Mackenzie (CRAAM) for solar observations at 15 THz. To evaluate and optimize the processing of solar flare signals, simulations were performed with synthetic Gaussian-shaped and flare-like signals under different noise levels, applying windowing functions and the Fast Fourier Transform (FFT). Experimental tests were conducted using HATS' sensor (a Golay cell) and a blackbody reference source, with temperature calibrated at 200$^\circ$C, to validate the methodology. Six window functions were analyzed (rectangular, Hamming, Hann, Blackman, Bartlett, and Flat-top) and assessed for spectral leakage and amplitude loss. The results show that, although the rectangular window exhibited the lowest Root Mean Squared Error (RMSE) in synthetic simulations (approximately 4\% under high noise), it was shown to be inaccurate for real observational data due to significant spectral leakage. In contrast, the Flat-top window provided greater accuracy for HATS observational data, reducing the mean error from 70.69 mV (rectangular) to 13.25 mV, despite a higher standard deviation of 36.60 mV. These findings allow for efficient signal restoration with minimized magnitude loss.

\end{abstract}
\begin{keyword}
\kwd{Instrumentation and Data Management}
\kwd{Digital Signal Processing}
\kwd{THz}
\kwd{Integrated Sun Observations}
\end{keyword}

\end{frontmatter}

\section{Introduction}
     \label{S-Introduction} 

Solar flares are one of the many phenomena that occur in the Sun's atmosphere. They are energetic transient events where a large amount of energy, up to $10^{25}$~J, is released in a timescale of minutes. They are observed throughout the electromagnetic spectrum, but the emission of radiation in different spectral ranges differs in its physical mechanism \citep{Fletcher2011SSRv..159...19F}.

Observing the Sun in the mid-infrared, corresponding to the THz range, provides unique diagnostics of the energy transfer mechanism from its release to the eruption phase in the chromosphere \citep{trottet2015,2013ApJ...768..134K,penn2016,Miteva2016,2017A&A...605A.125S,Guigue2018SpWea..16.1261G,Lopez2022A&A...657A..51L,2024MNRAS.532..705S,2025ApJ...988L..56Y,Miguel10.1093/mnras/stag885}.
To better understand the processes undergoing in solar flares and active regions, observations conducted in the sub-THz to mid-IR range, i.e. between 3~mm (100~GHz) and 5~$\mu$m (60~THz), can provide insights about the physics of these phenomena that cannot be obtained from observations in other spectral ranges. 
However, this observation range has been little explored. The first solar-dedicated sub-THz telescope is the Solar Submillimeter Telescope (SST), operating since 1999 \citep{Kaufmannetal:2008}.

After SST, other instruments were designed to fill the lack of observations at this frequency range. We can mention the Solar-T  \citep{Kaufmann2012}, onboard a stratospheric balloon equipped with two photometers at 3 and 7 THz; the AR30T and the SP30T telescopes with microbolometer cameras observing at 30 THz \citep{Lopez2022A&A...657A..51L,kudaka2015,Guigue2018SpWea..16.1261G}. Recently, operations with the Mid-Infrared Imager (MIRI) have started, which uses Quantum Well Infrared Photodetector (QWIP) sensors for 37.5 and 60~THz, previously operating on the McMath-Pierce telescope \citep{penn2016}, now installed on the Goode Solar Telescope at the Big Bear Solar Observatory \citep{2025ApJ...988L..56Y}.

A flare can evolve over different timescales at different wavelengths. \cite{penn2016} performed mid-infrared observations of a flare with a rise time of approximately 4~s and an exponential decay time of approximately  $\tau \sim 10$~s, although flares in the THz (mid-IR) range can last for a few minutes \citep{Lopez2022A&A...657A..51L} to tens of minutes \citep{Guigue2018SpWea..16.1261G}. 

\begin{figure}[!h]
\centering
\includegraphics[width=0.9\textwidth]{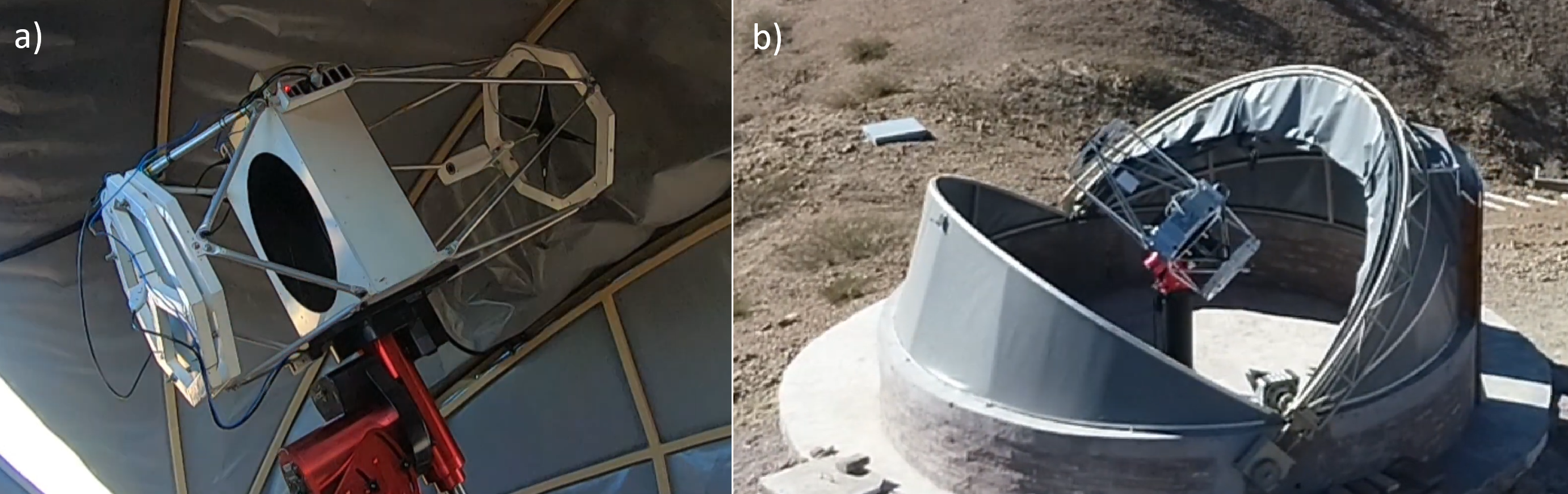}
\caption{HATS telescope, operated in OAFA in the Argentine Andes, with views from (a) inside and (b) outside the dome.}
\label{hats-ar}
\end{figure}

To explore the 15 THz spectral region, which is scarce in information due to the atmospheric opacity and technical complexity \citep{Penn2014LRSP...11....2P}, the ground-based mid-infrared High Altitude Terahertz Solar (HATS) telescope
\citep{Castro2020}, was developed at CRAAM and installed at Observatório Astronómico Félix Aguilar (OAFA) in the Argentinean Andes (Figure \ref{hats-ar}).

The objective of this work is to test and analyze the best window functions for the HATS data acquisition system, performing simulations and experiments to capture the amplitude of the incoming radiation into HATS as effectively as possible, with minimal loss in magnitude. 

\section{Description of the simulations and experiments}
 \label{S-Methodology}
\subsection{The HATS telescope}

\begin{figure}[!h]
    \centering
    \includegraphics[width=0.9\textwidth]{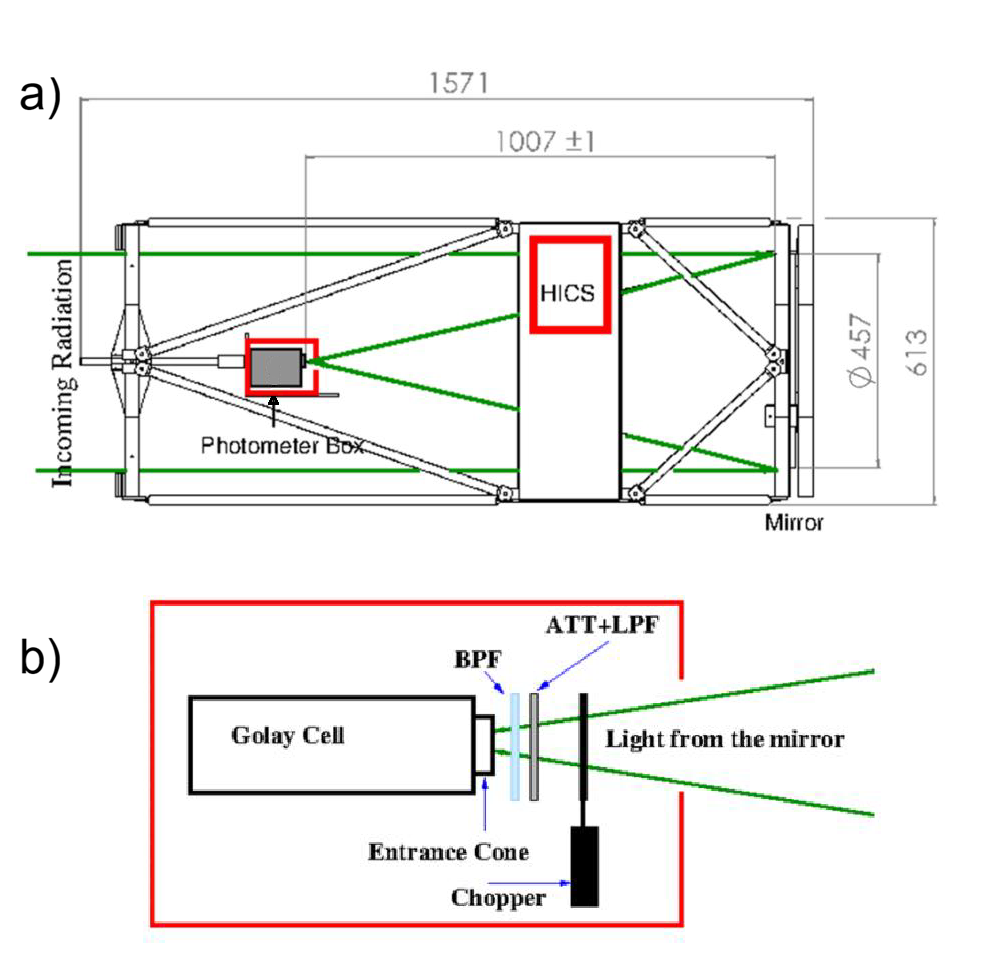}
    \caption{(a) General diagram of HATS, measurements in mm, containing THz radiation input, a spherical mirror, photometer box and HICS system. (b) Photometer box, containing fork chopper, filters, and Golay cell. The radiation path is represented by the green lines. Adapted from \cite{Castro2020}.}
    \label{fig:diagramaHATS}
\end{figure}

HATS optical system, as illustrated in Figure \ref{fig:diagramaHATS}, contains a THz radiation input (\ref{fig:diagramaHATS}a), in which the incoming radiation is reflected by a spherical mirror into a photometer box. The mirror's roughness reduces the IR radiation below 5~$\mu$m entering the system \citep{Castro2020}.

HATS data acquisition is performed by a Golay cell: a high-sensitivity wide-spectrum opto-acoustic photometer, able to detect radiation from $15$ to $2000~\mu$m \citep{Golay1,Golay2}. The THz light reflected by the mirror passes through a system containing a fork chopper, a passband filter centered at 15~THz, and a low-pass filter blocking $\lambda < 1~\mu$m before entering the Golay cell (Figure \ref{fig:diagramaHATS}b). The fork chopper operates as a mechanical resonator at its natural oscillation frequency of
20~Hz. This frequency was selected because, according to the Golay-cell manufacturer's specifications, the detector response is highest at modulation frequencies of $(20\pm5)$~Hz.

The HATS Interface and Control System (HICS), highlighted in Figure \ref{fig:diagramaHATS}a, is the electronic system that performs data conversion and recording. The captured signal is digitized by a 24-bit, 8-channel analog-to-digital converter (ADC), model AD7770 from Analog Devices, operating at 1 kHz. This signal was then sent to an ATMEL ATSAME-XPRO microcontroller platform running a FreeRTOS version of a Real-Time Operating System (RTOS) for processing. It is transferred, via Ethernet connection, to a desktop computer, the HATS Storage, Monitoring and Operation System (HOMS), which contains proprietary software that reads the data, applies windowing functions, and executes a Fast Fourier Transform (FFT) algorithm. This specific architectural configuration was selected to fulfill strict metrological requirements. The use of a 24-bit simultaneous-sampling ADC (AD7770) ensures a high dynamic range and {avoids} inter-channel {timing offsets associated with sequentially multiplexed ADC} architectures, which is essential for preserving the signal fidelity of the high-sensitivity Golay cell. Sampling at 1 kHz provides a substantial oversampling ratio relative to the 20 Hz modulation frequency, optimizing the spectral resolution for the subsequent FFT amplitude extraction. Furthermore, executing the data acquisition tasks under FreeRTOS on the ATSAME-XPRO platform {provides deterministic task scheduling for the acquisition process}. This approach {helps to minimize timing variations associated with software task scheduling} that could otherwise introduce artificial phase noise or spurious spectral leakage, thereby ensuring the long-term stability and reliability of the continuous solar observations. {With a sampling frequency of 1 kHz, the nominal sampling interval is 1 ms. In the present analysis, however, the reconstructed amplitudes are obtained from consecutive 1-s segments, which defines the effective temporal cadence of the recovered light curve.} 

The THz light entering the Golay cell is modulated by the fork chopper, which prevents saturation of the sensor. The output signal of the Golay cell is a sine wave. The modulation frequency of the fork chopper is 20 Hz, and the amplitude of the {Golay-cell output voltage varies with the incident THz radiation level. The voltage response of the HATS detector system to a controlled blackbody source was independently characterized by \cite{Kenshima2026Calibration}. Using blackbody temperatures between 100 and 500$^\circ$C, that study found an approximately linear relationship between the recovered detector voltage amplitude and the blackbody temperature. The present work focuses specifically on the influence of window selection on the recovery of this voltage amplitude.} 

{To recover the amplitude of the detector output associated with the incident mid-infrared radiation}, the FFT is applied to sequential sections of the {acquired} signal, from which {the spectral amplitude at approximately 20~Hz} is extracted. Since the sampled signal is truncated, it produces a rectangular window, and therefore, subjected to windowing effects and spectral leakage,  that can be reduced by applying appropriate windowing functions to taper the truncated signal \citep{lathi2007}. The raw HATS data consist of the measured digitized voltage, modulated at 20~Hz by the fork chopper, which is affected by $1/f$ (flicker or pink) instrumental noise.

\subsection{Signal Processing}

HATS raw data {consist} of time series of digitized voltage values modulated by the fork chopper. {The amplitude of the periodic voltage component varies with the radiation level incident on the detector. In the present work, this detector-voltage amplitude is recovered in } the frequency domain {using the FFT after application of window} functions to reduce spectral leakage {caused by signal truncation}. We briefly review these concepts below.

\subsubsection{Fast Fourier Transform} 
To calculate the Discrete Fourier Transform (DFT), the values of a time-domain function $x(t)$ must be sampled \citep{lathi2007}. The DFT is the Fourier Transform (FT) of a signal with samples repeated periodically, with the properties of the FT applying to the DFT.

\begin{equation}
    X(k) = \sum_{n=0}^{N-1}x(n) e^{-j 2 \pi nk/N} \ , 
\end{equation}
where $X(k)$ is the frequency-domain DFT output for the $k$-th frequency, $N$ is the total number of samples in the discrete signal (from $0$ to $N-1$), $n$ is the current sample index in the time domain, $k$ is the current frequency index ($0$ to $N-1$), and $x_n$ is the input signal value at the $n$-th sample.

\subsubsection{Window Functions} 
Windowing (or window functions) is the operation of multiplying a finite-\-duration signal $x(n)$ by a window $\psi (n)$. This method is widely used in Digital Signal Processing (DSP) to reduce spectral leakage, i.e., the dispersion of energy across different frequencies. The frequency-domain representation $\Psi (\omega)$ of a window function $\psi (n)$ is given by \citep{Jwo2021}

\begin{equation}
    \boldsymbol{\Psi(\omega) =
    \sum_{n=0}^{N-1}\psi(n)e^{-j\omega n}}.
    \label{eq:windowed}
\end{equation}

We selected six commonly used window functions to test for HATS data acquisition system: Rectangular, Hamming, Hann, Bartlett, Blackman and Flat-top \citep{prabhu2014,Jwo2021}. Each {window function} is multiplied by the truncated generated signal (synthetic or experimental). For each window function, the correction factors listed in Table~\ref{tab:correction_values} were applied to ensure accurate measurement of the amplitude of the incoming signal \citep{Harris1978,nuttall_1981_1280930,Liu2019ApplicationOF}. 

\begin{table}[!ht]
\caption{Correction factors for different windows
\citep{Harris1978}.}
\label{tab:correction_values}
\begin{tabular}{lc}
  \hline
  Window Function & Correction factor \\
  \hline
  Rectangular & 1.0 \\
  Hamming     & 1.9 \\
  Hann        & 2.0 \\
  Bartlett    & 2.0 \\
  Blackman    & 2.4 \\
  Flat-top    & 4.7 \\
  \hline
\end{tabular}
\end{table}

{For each window function, an amplitude correction factor was applied to compensate for the attenuation introduced by the window. This factor is obtained from the inverse of the coherent gain (CG) of the corresponding window \citep{Harris1978}.
}

{For a discrete window $w[n]$ of length $N$, the coherent gain (CG) is defined as}

\begin{equation}
   CG = \frac{1}{N}\sum_{n=0}^{N-1} w[n].
    \label{eq:coherent_gain}
\end{equation}
{The amplitude correction factor $C_w$ is then given by}

\begin{equation}
    C_w = \frac{1}{CG}.
    \label{eq:correction_factor}
\end{equation}
{Therefore, the amplitude obtained from the FFT at the modulation frequency
is corrected according to}

\begin{equation}
    A_\mathrm{corr}(f_\mathrm{chop})
    =
    C_w \, A_\mathrm{FFT}(f_\mathrm{chop}),
    \label{eq:corrected_amplitude}
\end{equation}
{where $A_\mathrm{FFT}(f_\mathrm{chop})$ is the amplitude extracted from the FFT spectrum at the chopper modulation frequency, approximately 20~Hz, and $A_\mathrm{corr}(f_\mathrm{chop})$ is the corresponding amplitude after compensation for the coherent loss introduced by the window.
}

{The correction factors listed in Table~\ref{tab:correction_values} were calculated from Eq.~\ref{eq:correction_factor}. For example, the rectangular window has a coherent gain of unity and therefore requires no amplitude correction, whereas tapered windows have coherent gains smaller than unity and consequently require correction factors greater than one.
}

\subsection{Simulations Setup}

We simulated solar flare lightcurve signals using Gaussian and asymmetric time profiles with added white and pink noise (more details below), then modulated by a 20~Hz sine function, reproducing the operation of the Golay cell modulated by the fork chopper. A 60 Hz signal with an amplitude of 0.2 (relative to the maximum amplitude of the synthetic lightcurve) was added to simulate the electrical grid and a 2 Hz signal to simulate a low-fre\-quen\-cy component, in order to verify the influence of spurious signals on the results. We also added contributions of white and pink noise, {scaled} from 0.1 to 0.9 {relative to} the amplitude of the synthetic lightcurve. For each value of the scaling factor~$\alpha$, 1000 Monte Carlo realizations were generated using different random seeds. White and pink noise were added simultaneously to the synthetic signals. The simulated signal can be written as

\begin{equation}
\begin{aligned}
y(t) ={}& y_\mathrm{mod}(t)
       + y_{60}(t)
       + \alpha n_\mathrm{white}(t) \\
       &+ \alpha n_\mathrm{pink}(t)
       + y_2(t),
\end{aligned}
\label{eq:simulated_noise}
\end{equation}
{where $y_\mathrm{mod}(t)$ is the synthetic profile modulated at the chopper frequency, $n_\mathrm{white}(t)$ is a zero-mean, unit-variance Gaussian white-noise realization, and $n_\mathrm{pink}(t)$ is a pink-noise realization generated with $\beta =1$. The same scaling factor $\alpha$ was applied to both stochastic components, with $\alpha = 0.1,\, 0.3,\, 0.5,\, 0.7,$ and $0.9$.}

{To evaluate the impact of stochastic interference on signal restoration, white and pink noise realizations were added simultaneously to the synthetic signals according to Eq.~\ref{eq:simulated_noise}. Each stochastic component was scaled by $\alpha \in \{0.1, 0.3, 0.5, 0.7, 0.9\}$ relative to the maximum synthetic lightcurve amplitude. Table~\ref{tab:noise_parameters} summarizes the input standard deviations for the individual noise realizations, the combined stochastic noise ($\sigma_\mathrm{stochastic} = \sqrt{\sigma_\mathrm{white}^2 + \sigma_\mathrm{pink}^2}$), and the overall standard deviation ($\sigma_\mathrm{total}$) incorporating the deterministic 60~Hz and 2~Hz sinusoidal interference components.
}

{For ground-based observations at 15~THz, temporal variations in atmospheric transmission constitute an additional source of low-fre\-quen\-cy fluctuations in the detected signal. In particular, changes in the atmospheric water-vapor content and in the airmass along the telescope line of sight may produce gradual variations in both the detected baseline and signal amplitude. Hereafter, these slowly varying changes associated with atmospheric transmission are referred to as atmospheric drifts.}

{For the HATS-mir observing band, \citep{Castro2020} estimated the atmospheric transmission using ATRAN models for a mid-altitude site. In the 12--20~THz range, the atmospheric transmission was found to be only weakly dependent on precipitable water vapor (PWV) for values between 2.3 and 10~mm, with a mean optical depth of approximately $\tau_\nu=0.35$. The atmospheric attenuation can be expressed as}

\begin{equation}
   A(\nu)=\exp(-\tau_\nu \zeta),
    \label{eq:atmospheric_attenuation}
\end{equation}
{where $\zeta=1/\sin(\phi)$ is the airmass for an elevation angle $\phi$. Consequently, atmospheric fluctuations are expected to produce slowly varying changes in the intensity of the radiation reaching the detector. These variations can therefore modulate the amplitude of the signal measured at the chopper frequency and remain present in the reconstructed amplitude time series after
demodulation.}

\begin{table}[!t]
\caption{Parameters of the synthetic noise components and resulting standard deviations for each scaling factor $\alpha$.}
\label{tab:noise_parameters}
\begin{tabular}{ccccc}
\hline
Scale Factor $\alpha$ &
$\sigma_\mathrm{white}$ (V) & 
$\sigma_\mathrm{pink}$ (V) & 
$\sigma_\mathrm{stochastic}$ (V) & 
$\sigma_\mathrm{total}$ (V) \\ 
\hline
0.1 & 0.100 & 0.100 & 0.141 & 0.371 \\
0.3 & 0.300 & 0.300 & 0.424 & 0.550 \\
0.5 & 0.500 & 0.500 & 0.707 & 0.795 \\
0.7 & 0.700 & 0.700 & 0.990 & 1.055 \\
0.9 & 0.900 & 0.900 & 1.273 & 1.324 \\
\hline
\end{tabular}
\end{table}

{The 60-Hz and 2-Hz sinusoidal components were maintained at fixed amplitudes of 0.2 and 0.5, respectively, for all noise levels. Therefore, the quoted noise level refers to the scaling independently applied to each stochastic component and not to the standard deviation of the total added noise. For each value of $\alpha$, 1000 Monte Carlo realizations were generated}.

The analysis of the simulated signals, applying FFT (\texttt{fftpack}) and window functions, were performed using the Python SciPy library \citep{scipy_windows}. The first synthetic signal $g[n]$ is a Gaussian function defined as:
\begin{equation}
    g(n) = A \exp\left[ -\frac{(n T_s - \mu)^2}{2\sigma^2} \right] \ , 
\end{equation}
where $A$ is the amplitude, $n = 0, 1, \dots, N-1$ is the discrete time index, $T_s = 1$~ms is the sampling period, $\mu = \frac{(N-1)T_s}{2}$ is the function center, and $\sigma = \frac{(N-1)T_s}{10}$ is the standard deviation.

The second synthetic signal $h(n)$ is asymmetric, composed of two parts: a rapid rise, and a slow decay, reassembling a solar flare,
\begin{equation}
\label{eq:flare_curve}
h(n) = \left \{
\begin{array}{l@{\quad}l}
\exp \left[{-\frac{(t_\mathrm{p} - n)^2}{2 t_r^2}}\right] & \text{if } n < t_\mathrm{p} \\
&\\
\exp\left[{-\frac{(n - t_\mathrm{p})}{\text{$t_d$}}}\right] & \text{if } n \ge t_\mathrm{p}
\end{array} \right .
\end{equation}
where $t_p$ is the peak time, $t_r$ is the rise time, and $t_d$ is the decay time. The parameter values for both synthesized signals are shown in Table \ref{tab:synthetic_signals}. The Gaussian time profile has a duration of 30~s, and the asymmetric signal, resembling the behavior of a flare (rapid rise and slow decay), has a duration of 30 seconds. 
%
\begin{table}[!t]
\caption{Parameters of the synthetic signals.}
\label{tab:synthetic_signals}
\begin{tabular}{lcc}
  \hline
  Parameter & Gaussian Signal & Asymmetric Signal (Flare) \\
  \hline
  $A$            & 2.0        & 1.0 \\
  $T$            & 1 ms       & 1 ms \\
  $f$            & 1000 Hz    & 1000 Hz \\
  $N$            & 30000      & 30000 \\
  $n$            & 30 s       & 30 s \\
  $t_p$ (peak)   & --         & 10 s \\
  $t_r$  (rise)  & --         & 6 s \\
  $t_d$ (decay)  & --         & 10 s \\
  \hline
\end{tabular}
\end{table}

{Pink noise was adopted as a model for the low-fre\-quen\-cy noise component of the Golay detector. The power spectral density of this noise signal was generated using the \texttt{colorednoise} library, based on \cite{Timmer1995A&A...300..707T}, with $\beta=1$.
}
 
{In this model, the power spectral density follows}

\begin{equation}
   S(f) \propto \frac{1}{f^\beta}.
    \label{eq:colored_noise}
\end{equation}
{The exponent $\beta$ defines the spectral slope of the generated colored noise. For $\beta=0$, the power spectral density is frequency independent, corresponding to white noise, whereas $\beta=1$ corresponds to pink, or flicker, noise. Therefore, $\beta=1$ was adopted in the present simulations to reproduce an approximately $1/f$ low-fre\-quen\-cy noise component.}

{For ground-based observations at 15 THz, atmospheric transmission variations may introduce slowly varying changes in the intensity of the radiation reaching the detector. These variations can affect the amplitude of the signal measured at the chopper frequency and therefore  remain present in the reconstructed amplitude time series. In addition to atmospheric effects, the solar emission itself can exhibit $1/f$ noise-like behavior \citep{Simoes2015SoPh..290.3625S,Castro2016SoPh..291.2003G}.}

Both signals, $g(n)$ and $h(n)$, in the time domain, were divided into one-second segments to reproduce HATS operation to capture the short time variations during solar flares, multiplied by a window function, converted to the frequency domain via FFT, then applying correction factors. The amplitude at 20 Hz was then obtained. To verify the error between the reconstructed signal in this manner and the original signal, the root mean square error (RMSE, Eq.~\ref{eq:rmse}) was used to compare the original synthetic signals with their respective reconstructed ones.
\begin{equation}
\mathrm{RMSE} = \sqrt{\frac{1}{N} \sum_{i=1}^{N} (y_0-y_r)^2} \ ,
\label{eq:rmse}
\end{equation}
where $N$ is the total number of samples, $y_0$ is the original signal and $y_r$, the FFT amplitude at 20~Hz. The results of the simulations test are presented in Section \ref{sec:results_sim}. 

\subsection{Experimental Tests Setup} 

\subsubsection{Bench experiments}

\begin{figure}[!h]
    \centering
    (a)\par
    \includegraphics[width=0.82\textwidth]{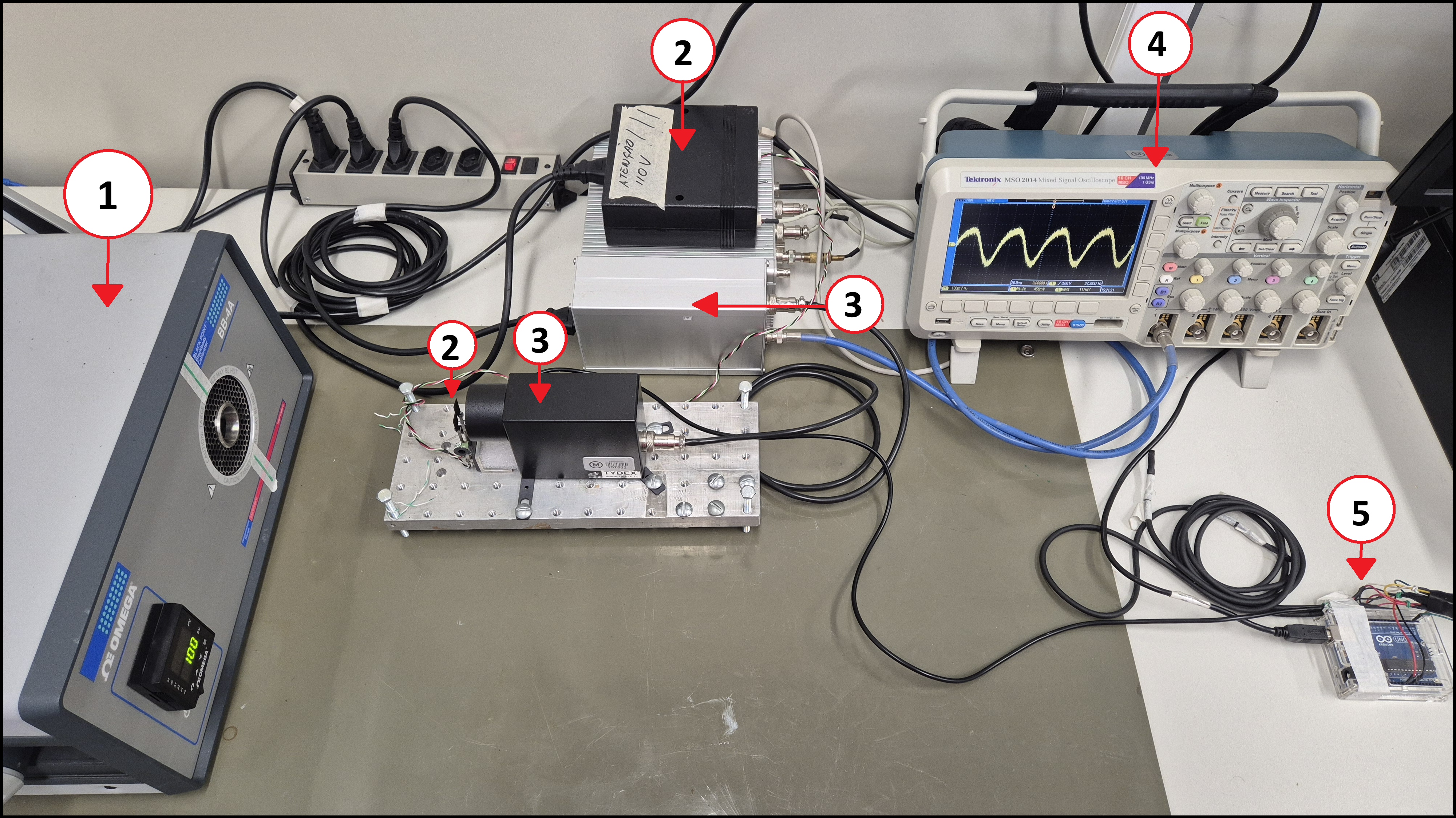}
    \vspace{3mm}\par
    (b)\par
    \includegraphics[width=0.82\textwidth]{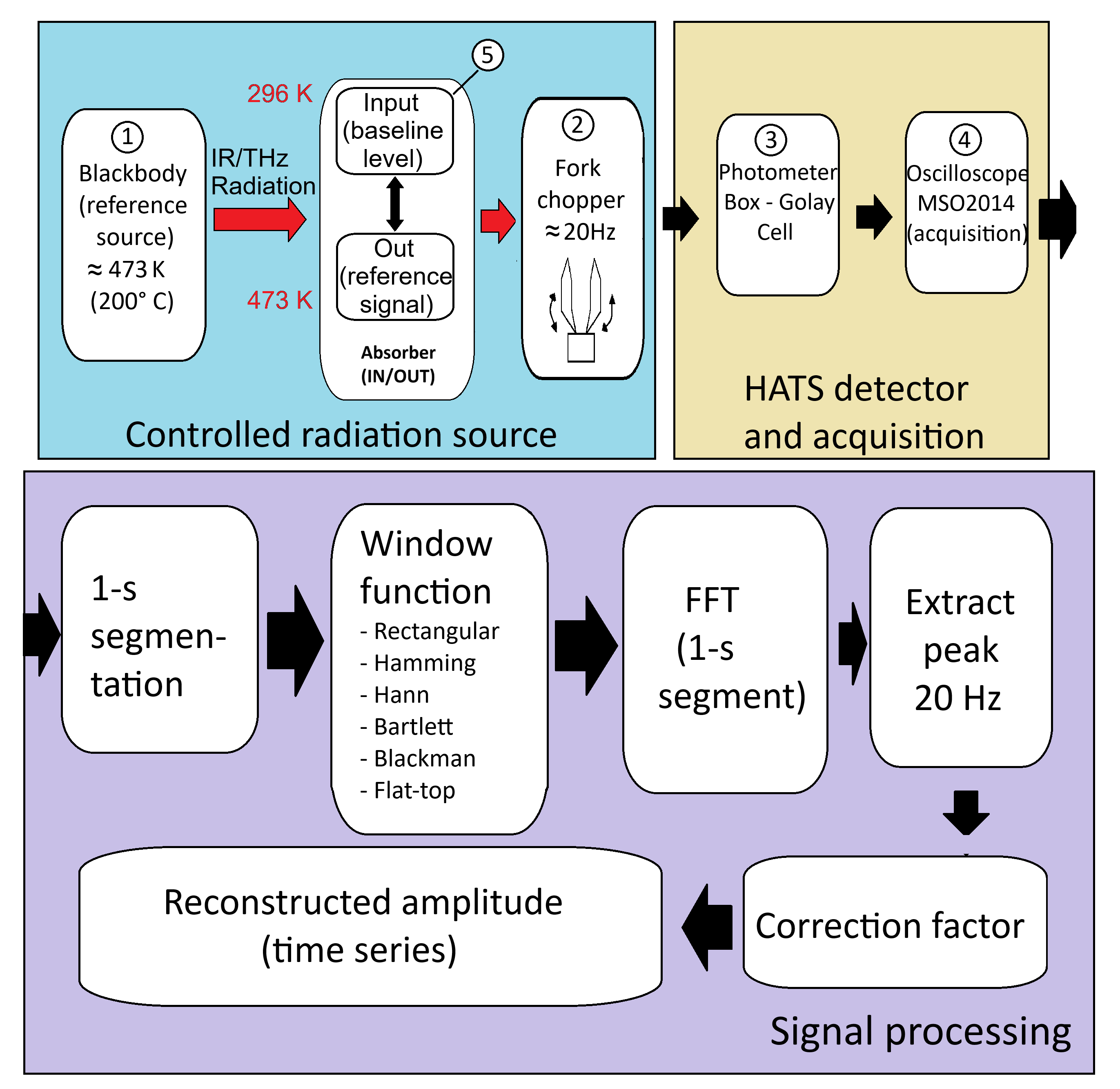}
    \caption{ 
    {Experimental } setup {and signal-processing workflow}.
    {(a) Experimental bench used for the controlled blackbody measurements: } \textcircled{\scriptsize{1}} Dwyer Omega BB-4A blackbody calibrator, \textcircled{\scriptsize{2}} Thorlabs fork chopper with MC1000A control unit, \textcircled{\scriptsize{3}} Tydex Golay Cell model GC-1P with amplifier unit, \textcircled{\scriptsize{4}} Tektronix MSO2014 digital oscilloscope, and \textcircled{\scriptsize{5}} Arduino Uno R3 microcontroller platform with Dallas DS18B20 temperature sensor.
    {(b) Functional diagram of the blackbody reference, fork-chopper modulation, detector acquisition, and signal-processing procedure.
    }}
    \label{fig:gerador20Hz}
\end{figure}

An experimental setup was also designed to test the performance of the different window functions on the acquisitions of the signal. These bench tests included a Dwyer Omega BB-4A blackbody reference source, HATS detector system (Tydex Golay Cell model GC-1P with amplifier unit with a Thorlabs fork chopper with MC1000A control unit), Tektronix MSO2014 digital oscilloscope and Dallas DS18B20 temperature sensors connected to an Arduino Uno R3 microcontroller platform (details in Figure \ref{fig:gerador20Hz}). The fork chopper modulates the signal at 20 Hz, which enters the photometer housing where the Golay cell is located. The Golay cell output is read with the oscilloscope. The blackbody reference source operates in a temperature range from 100 to 982 °C. The Arduino platform reads the ambient temperature for comparison with the calibrated blackbody temperature.

This experiment has the objective of simulating a transient event, like a solar flare. The blackbody reference source temperature was set to 200~$^\circ$C (approximately 473~K). The {200$^\circ$C set point was selected as a controlled reference temperature for the transient experiment described here. A broader characterization of the same HATS detector system using the BB-4A blackbody source over the 100--500$^\circ$C range is presented by \cite{Kenshima2026Calibration}, where the voltage-to-temperature response of the acquisition system was evaluated independently. The } absorber (at a room temperature of 296.15~K) was quickly lifted, unblocking the path between the source and the detector, creating a sudden signal increase in the Golay cell, maintained for 10~s and then the absorber was replaced in its original position (Figure \ref{fig:gerador20Hz}).  The experiment was performed 25 times. The signals for each test have around 20 s duration, 10 s over the blackbody and 5 s over the absorber at the beginning and end. The average signal from the 25 samples was subjected to the same parameters described in the Simulations section. The results of the bench test are presented in Section \ref{sec:results_bench}.

{The Dwyer Omega BB-4A is an adjustable blackbody reference source operating from 100 to 982$^\circ$C. The desired cavity temperature is selected and maintained by the instrument's built-in digital PID controller. According to the manufacturer's specifications,
the BB-4A has a temperature stability of $\pm 0.15^\circ$C or better, an accuracy of $\pm 1^\circ$C and $\pm 0.25$\% of the indicated
reading, and a cavity emissivity of 0.99. The unit is supplied with a calibration certificate traceable to the National Institute
of Standards and Technology (NIST) at three temperature points. In the experiment reported in this work, the temperature was set to
200~$^\circ$C (approximately 473~K). The manufacturer's documentation consulted does not specify a fixed recalibration time interval. Therefore, rather than assigning an unsupported calibration-validity period, we refer to the specified temperature stability and traceable calibration of the instrument. The blackbody was used in this work as a
controlled reference source for the bench experiment and not as an absolute radiometric calibration of the solar observations.}

As shown in Figure \ref{fig:gerador20Hz}{a}, a transient signal {was } artificially generated in the experimental bench. The absorber is placed in front of the fork chopper \textcircled{\scriptsize{2}} generating an ambient temperature signal and, by removing the absorber, the Golay cell is filled with the blackbody reference source \textcircled{\scriptsize{1}} at {200~$^\circ$C (approximately 473~K)}. Changes in the amplitude in the signal were verified using the oscilloscope \textcircled{\scriptsize{4}}.

{The functional role of the blackbody reference source and the fork chopper is illustrated in Figure \ref{fig:gerador20Hz}b. The BB-4A provides a controlled infrared radiation level at {200~$^\circ$C (approximately 473~K)}. An absorber initially blocks the blackbody radiation, so that the detector receives radiation corresponding approximately to the ambient-temperature condition. When the absorber is removed, radiation from the blackbody reaches the fork chopper, which periodically modulates the incident flux at approximately 20 Hz before it enters the Golay cell. The resulting detector voltage is then acquired by the oscilloscope and processed in consecutive 1-s segments. Each segment is multiplied by a selected window function, transformed to the frequency domain, and the amplitude at the chopper modulation frequency is extracted and corrected by the corresponding window correction factor.}

\subsubsection{Tests with observational data}

The final experiment consisted of using observational HATS data, obtained at OAFA, from a solar scan obtained on April 09, 2025, from 13:15 to 13:18 UTC. A solar scan is obtained by aiming the telescope away from the Sun and moving the telescope pointing in the azimuthal direction across the Sun, through the disk center. Table \ref{tab:signalparams} summarizes the general characteristics of the data.
\begin{table}[!t]
\caption{Parameters of signal acquisition and sampling.}
\label{tab:signalparams}
\begin{tabular}{lr}
  \hline
  Parameter & Value \\
  \hline
  Capture Date & 2025-04-09 \\
  Total Number of Samples &  $180\times 10^3$  \\
  Cadence (Sampling Interval) & $1 \times 10^{-3}$~s \\
  Sampling Frequency ($f_s$) & $1000$ Hz \\
  Samples per segment ($N$) & $1000$ (1~s) \\
  Number of Segments & 180 \\
   Total Signal Duration & 180  s \\
  FFT Frequency Resolution ($\Delta f$) & 1 Hz \\
   \hline
\end{tabular}
\end{table}

\section{Results}\label{sec4}
\subsection{Results of the simulations tests}
\label{sec:results_sim}

\begin{figure}[!t]
\centering
\includegraphics[width=0.9\textwidth]{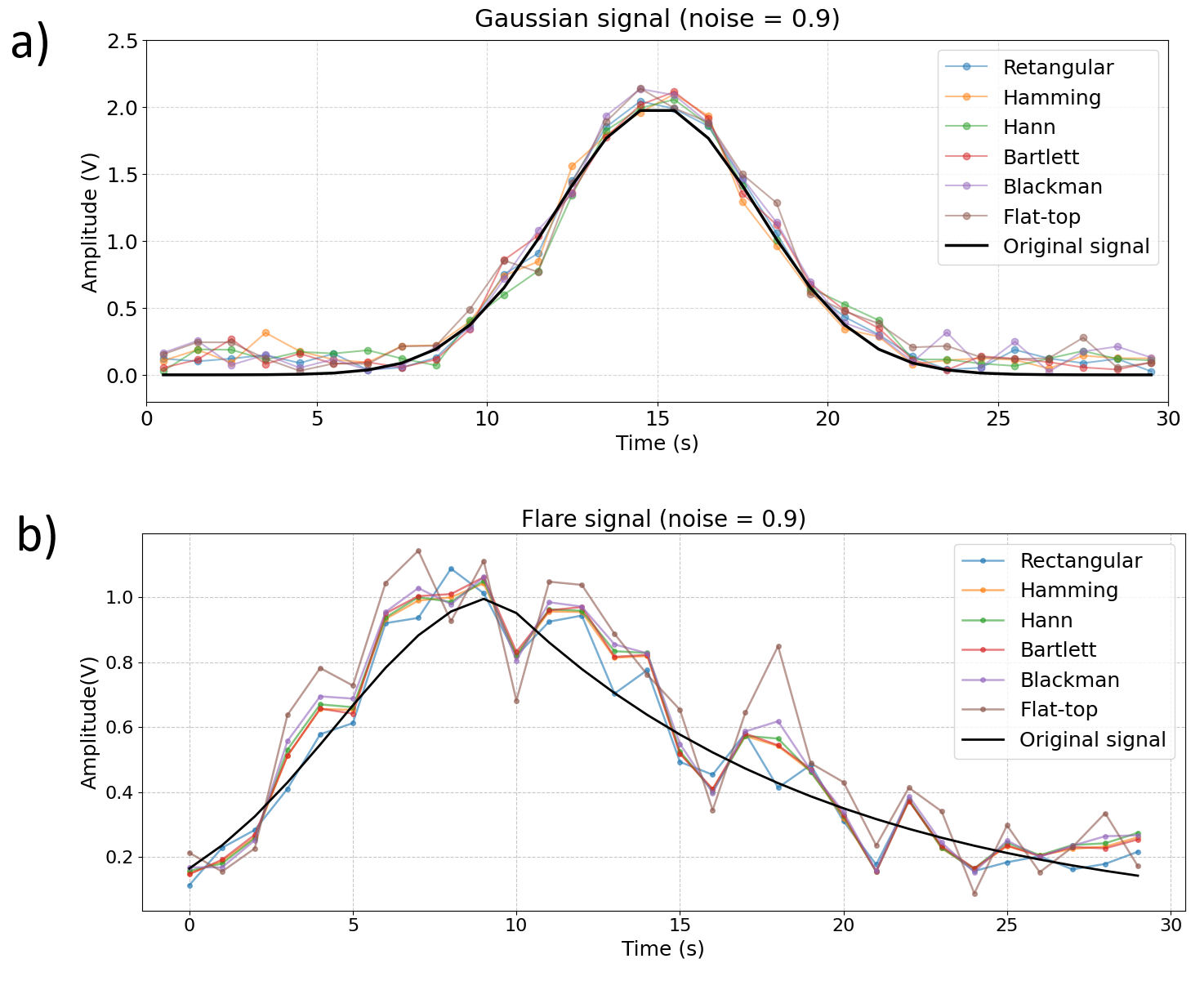}
\caption{Comparison of the reconstruction using all window functions and the original signals: (a) Gaussian and (b) flare.}
\label{fig:picos_gaussiana_simulada}
\end{figure}

The average of the reconstructed signals using the FFT method for each window function are presented in Figure~\ref{fig:picos_gaussiana_simulada}, in comparison with the original gaussian and flare signals. Only the results for the noisiest case are shown, for all window functions. Visually, all window functions reproduced the original shape of the signals, with rectangular and Hamming being closest to the originals, while Flat-top showed higher deviations. 

\begin{figure}[!t]
    \centering
     \includegraphics[width=0.9\textwidth]{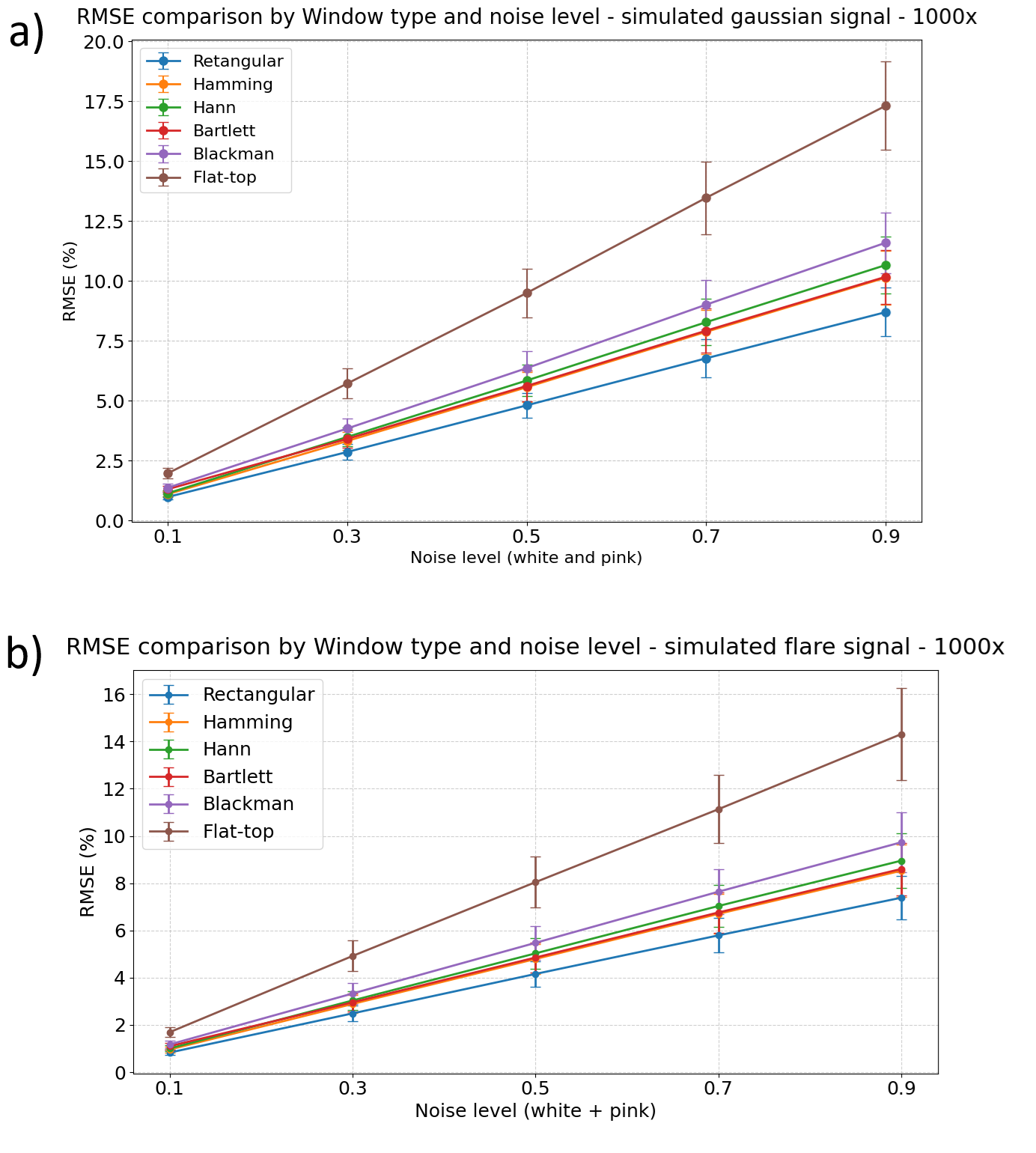}

    \caption{RMSE analysis of all window functions, for added noise levels 0.1 to 0.9 for (a) gaussian signal (b) simulated flare signal.}
    \label{fig:rmse_simulacao}
\end{figure}

The RMSE results are shown in Figure \ref{fig:rmse_simulacao} for all window functions and added noise levels (0.1 to 0.9). The RMSE values follow linearly with the added noise levels, as expected; however, the Flat-Top function gives the worse results, with RMSE values up to 10\% (for the noise level at 0.9), while the rectangular function (no windowing) results in the lowest RMSE values, reaching 4\% for the noisiest case. The other window functions give very similar results, reaching the maximum RMSE around 5\% for the noisiest case.%

\subsection{Results of the bench tests}
\label{sec:results_bench}

\begin{figure}[!t]
    \centering
    \includegraphics[width=0.8\textwidth]{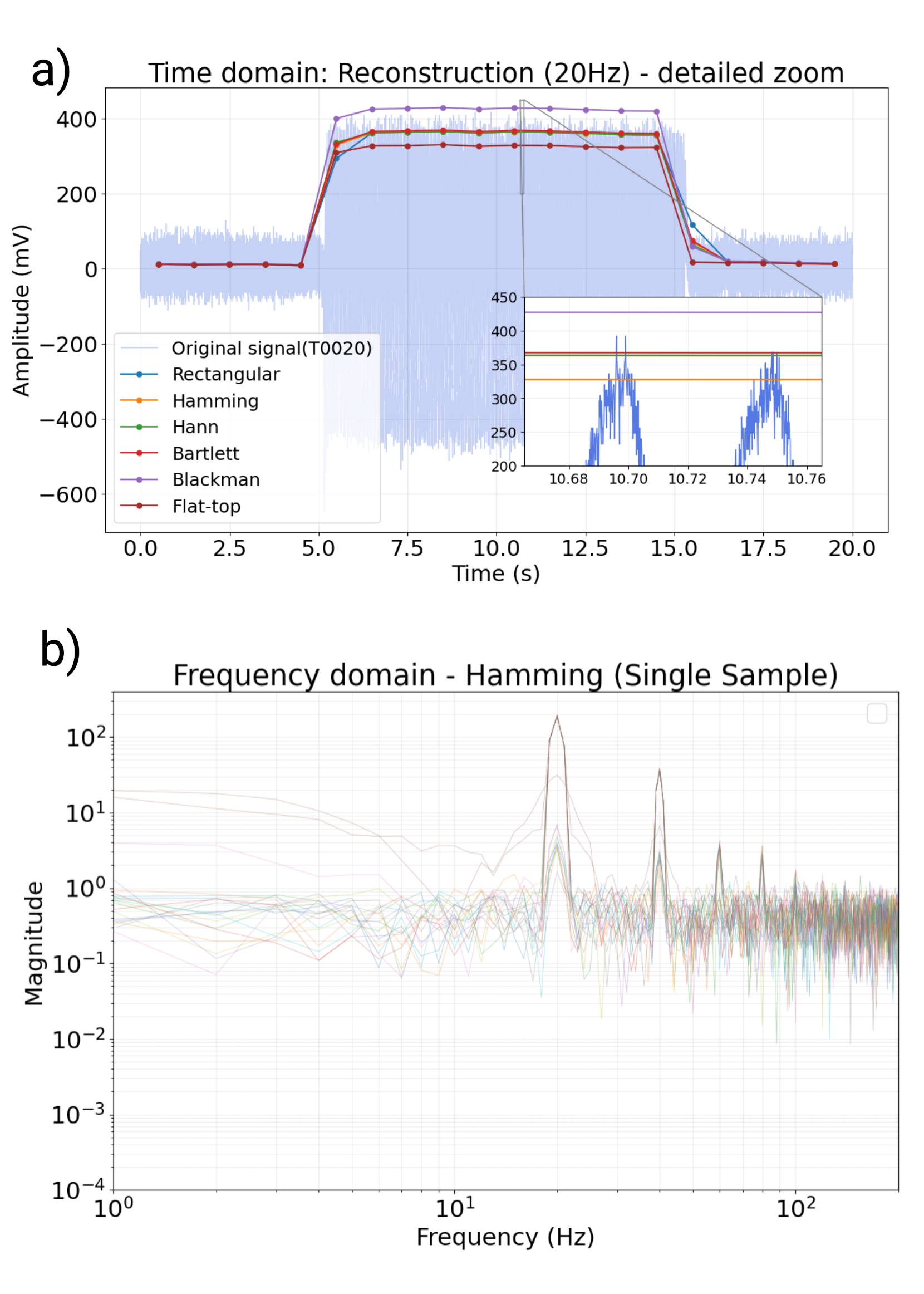}
    \caption{Analysis of the reconstruction (a) Comparison of the reconstruction of the average signal obtained on the test bench with all windows, using peak values at 20~Hz (b) Frequency spectra by segment with Hamming window.}
    \label{fig:hamming_bancada}
\end{figure}

The main results of the bench tests are presented in Figure \ref{fig:hamming_bancada}a, with the comparison of the original signal (blue shade) against the reconstructed signal from using all window functions. It shows the difference in radiation between the blackbody source and the fork chopper. When the absorbing material, at room temperature, is placed in front of the source (Figure \ref{fig:gerador20Hz}), the output is 0~V (with the system noise). This indicates that the THz radiation generated by the absorbing material at the room temperature is below the sensitivity of the detection system.

Since there are no original ground truth values obtained on the bench due to the presence of white and power-grid noise, we visually compare all windowed reconstruction results (Figure \ref{fig:hamming_bancada}a). We note that the minimum amplitudes of the reconstructed signals, i.e., near ambient temperature with the absorbing material, are very similar. However, the signal from the blackbody reference source presents visible differences between the windows: Flat-top yields the highest amplitudes (closer to the peaks of the registered signal, shown in gray in Figure~\ref{fig:hamming_bancada}a), while the rectangular window yields the lowest, due to significant energy loss from spectral leakage.

In the FFT spectra in Figure \ref{fig:hamming_bancada}b the 20~Hz component is dominant but also a low frequency component, a 60~Hz component (from the power-grid) and a 40 Hz component, likely to be a harmonic effect of the chopper.

\subsection{Results of the tests with HATS data}
\label{sec:results_hats}

\begin{figure}[!t]
    \centering
    \includegraphics[width=0.8\textwidth]{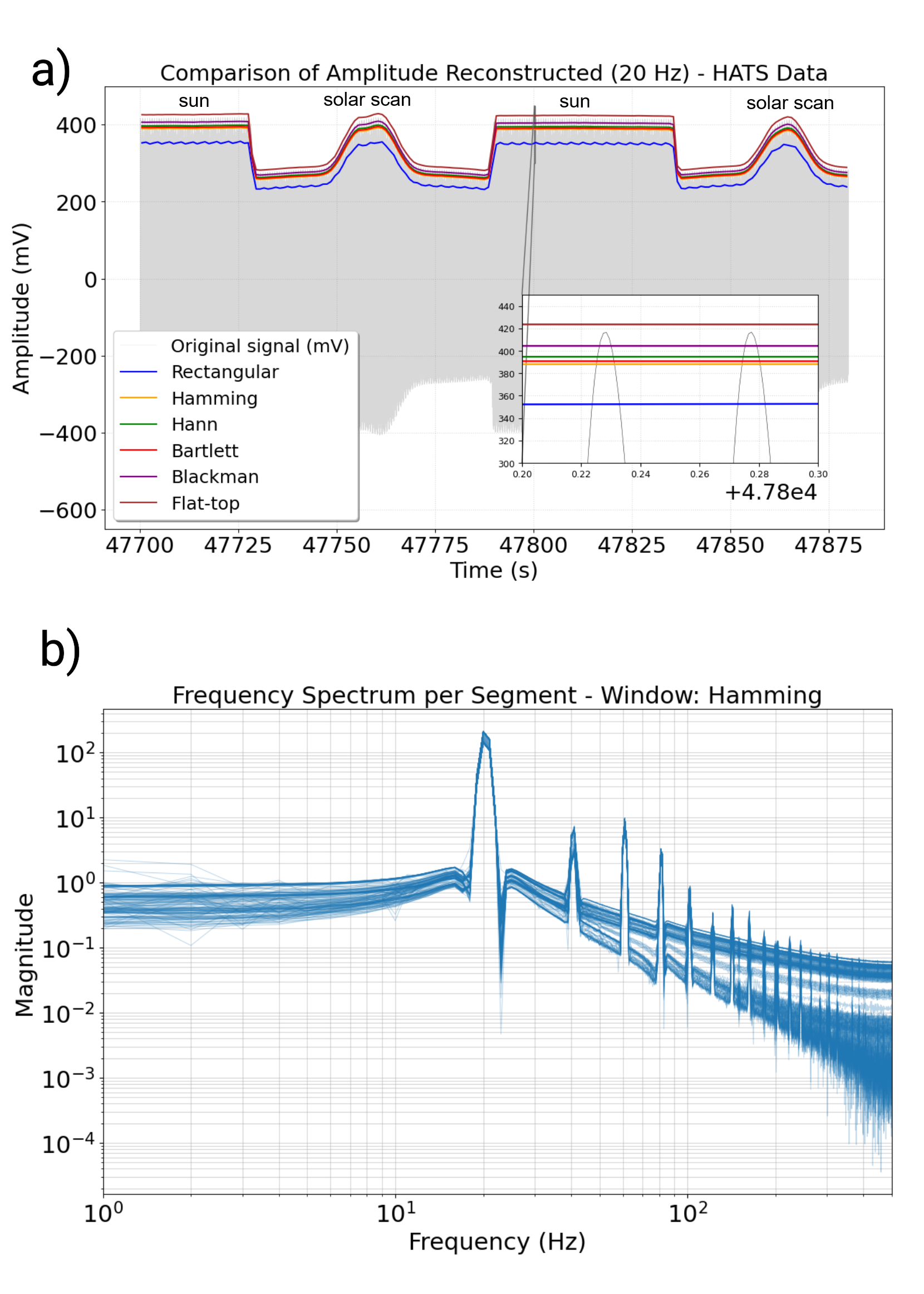}
    \caption{Comparison of HATS signal reconstruction with Hamming window (a) Original signal vs. reconstructed with all windows by peaks at 20~Hz (b) Frequency spectra per segment. }
    \label{fig:hamming_HATS}
\end{figure}

The results of the analysis of the solar scan with HATS are described in this section. Figure~\ref{fig:hamming_HATS} shows a comparison of the observational signal with the reconstructed signal for all windows. The envelope of the signal in Figure \ref{fig:hamming_HATS} a shows a section of a solar observation, starting with the telescope tracking the Sun, with a sudden drop in the amplitude as HATS was aimed away from the Sun (sky), a scan (the Gaussian-like shape), then returning to track the Sun. This procedure was then repeated. The shape of the reconstructed signal closely resembles the curve of the original signal, with a small downward vertical shift in the case of the Hamming window (Figure~\ref{fig:hamming_HATS}a). We notice that there are other lower-intensity components in the frequency spectrum (Figure~\ref{fig:hamming_HATS}b), markedly the possible harmonic at 40 Hz and the 60 Hz mains, a sequence of other harmonics, in addition to the reduction in power after 20~Hz, characteristic of pink noise. 

\begin{table}[!t]
\caption{Performance by Windowing Type -- HATS observational data} \label{tab:performance_hats_en}
\begin{tabular}{lcccc}
  \hline
  Window & Mean (mV) & Std. Dev. (mV) & Mean Err. (mV) & Error (\%) \\
  \hline
  Rectangular & 347.30 & 11.00 & -70.69 & 20.35 \\
  Hamming     & 378.35 & 22.25 & -39.64 & 10.48 \\
  Hann        & 383.61 & 24.95 & -34.38 & 8.96  \\
  Bartlett    & 391.53 & 30.38 & -26.46 & 6.76  \\
  Blackman    & 388.93 & 26.62 & -29.06 & 7.47  \\
  Flat-top    & 404.74 & 36.60 & -13.25 & 3.27  \\
  \hline
\end{tabular}
\end{table}

The quantitative performance of each windowing function applied to observational HATS data is detailed in Table \ref{tab:performance_hats_en}. The data reveals a clear trade-off between bias and variance; the rectangular window exhibited the lowest standard deviation (11.00 mV) but the highest mean error (70.69 mV), indicating substantial power loss. Conversely, the Flat-top window achieved the best amplitude recovery with a mean error of only 13.25 mV, which is an improvement of approximately 81\% in accuracy compared to the rectangular approach. The Bartlett and Blackman windows also showed robust performance, with mean errors of 26.46 mV and 29.06 mV, respectively, effectively mitigating the scalloping loss caused by frequency-bin misalignment in the telescope's 20 Hz modulation 

\section{Discussion}

According to the simulations with Gaussian and non-Gaussian signals, the rectangular window presents the lowest RMSE values, followed by the Hamming and Hann windows, when taking the highest noise levels (0.9). 

Regarding the bench tests, the window functions exhibited distinct behaviors in amplitude recovery under high-noise conditions. The Flat-top window yielded the highest amplitude values, effectively reaching the crests of the modulated signal. Conversely, the Rectangular window recovered the smallest amplitude. For these noisy bench measurements, the Hann and Hamming windows provided the most balanced results, tracking the average signal envelope without overestimating the peaks caused by noise. 

{When the } HATS observational data  {were analyzed, the relative performance ranking of the window functions differed from that obtained in the synthetic and bench experiments. In particular, } the Flat-top, Bartlett, and Blackman windows yielded the highest reconstructed amplitudes (Figure~\ref{fig:hamming_HATS}a). This {difference in the relative performance of the window functions compared with the } bench tests is primarily attributed to the spectral complexity and harmonic interference inherent in the telescope  {signal acquired } at OAFA (Figure~\ref{fig:hamming_HATS}b){, compared with the laboratory bench signal }(Figure~\ref{fig:hamming_bancada}). 

With real observational data, the 20~Hz modulation frequency may not align perfectly with the center of an FFT bin. Windows with wider main lobes, such as the Flat-top and Blackman, effectively mitigate scalloping loss—the amplitude attenuation that occurs due to frequency-bin misalignment. While the rectangular window suffers significant power loss from spectral leakage in these conditions, the broader response of the Flat-top and Blackman windows ensures a more complete recovery of the carrier's energy, even in the presence of the complex harmonic structure seen in the HATS spectrum. The absolute {radiometric calibration of HATS solar observations } faces a fundamental challenge due to the lack of a well-defined brightness temperature for the quiet Sun at 15~THz. As discussed by \cite{Lena1970}, observations at this wavelength (20~$\mu$m) probe the solar {temperature-minimum } region, with estimated values
ranging from 4200 to 4400~K; however, the scarcity of contemporary high-precision measurements hinders {an unambiguous absolute calibration of the solar signal. This limitation is distinct from the instrumental voltage-to-temperature calibration of the HATS acquisition system, which was independently characterized using a controlled blackbody source by \cite{Kenshima2026Calibration}}. Given this uncertainty, the fidelity of the retrieval method becomes the primary metric for evaluation. In this context, experimental results demonstrate that the Flat-top and Bartlett windows achieved superior performance in amplitude reconstruction. According to Table \ref{tab:performance_hats_en}, the Flat-top window yielded the lowest absolute amplitude error, approximately 13 mV ($\approx 3\%$), indicating improved amplitude recovery despite the higher standard deviation. The analysis of Figure \ref{fig:hamming_HATS} quantitatively supports this effectiveness, showing that these functions allow the retrieved sinusoid amplitude to achieve the highest adherence to the original HATS signal, minimizing distortions inherent to the windowing and FFT process, thus establishing them as the most robust techniques for scientific data extraction at THz frequencies.

\section{Conclusions}
In this work we present the data acquisition system of the HATS telescope, the first in operation to observe the Sun at 15 THz \citep{Castro2020}, based on an FFT method to extract the amplitude of the incoming THz radiation, and evaluate the efficiency of different window functions using simulations, bench tests and actual observational data. We also briefly describe the physical (mechanical and optical), electronic, and computational structure for the data acquisition of the HATS telescope. 

To simulate the behavior of signal acquisition, computational simulations were performed with Gaussian and flare-like time series. These signals were divided into 1-second segments, and for each segment, a window function was applied, and using FFT,
the FFT amplitudes at the same frequency of the HATS chopper (20~Hz) were obtained and the signal reconstructed.

Six different window functions were compared to recover the amplitude of the signal modulated by the chopper. In controlled simulations, the rectangular window minimized RMSE values, but proved inadequate for experimental data due to its high sensitivity to spectral leakage.

Experimental results demonstrated that the choice of the optimal window depends on the signal environment. In noisy bench tests, the Hann and Hamming windows offered superior stability. However, for HATS observational data, the Flat-top and {Bartlett } windows achieved superior performance. Specifically, the Flat-top window yielded the lowest absolute amplitude error, approximately 13 mV, proving most effective at mitigating scalloping loss and harmonic interference.

The absolute validation of the signals retrieved by the HATS telescope faces a challenge due to the lack of a well-defined brightness temperature for the quiet Sun at 15 THz \citep{Lena1970}. Our study demonstrates that selecting {an appropriate window function can substantially reduce errors in the recovery of the detector voltage amplitude. These results complement the independent voltage-to-temperature calibration of the HATS acquisition system reported by \cite{Kenshima2026Calibration}. While that study establishes the relationship between the recovered detector voltage and blackbody temperature, the present work quantifies how the choice of window function affects the fidelity of the recovered amplitude under synthetic, laboratory, and observational conditions}.

\begin{acks}
We would like to thank the reviewer for the comments and suggestions that helped to improve the clarity of the paper. We acknowledge support from Fundo Mackenzie de Pesquisa e Inovação (Mack\-Pes\-qui\-sa) and Fundação de Amparo à Pesquisa do Estado de São Paulo (FA\-PESP) 2013\-/24155-3 and 2022\-/15700-7. GGSK acknowledges financial support from the Coordenação de Aperfeiçoamento de Pessoal de Nível Superior - Programa de Suporte à Pós-Graduação de Instituições Comunitárias de Educação Superior (CAPES - PROSUC, modality I - 2024). PJAS acknowledges support from Conselho Nacional de Desenvolvimento Científico e Tecnológico (CNPq) grant 305808/2022-2.
\end{acks}

\bibliographystyle{spr-mp-sola}
\bibliography{refs}  

\end{document}